\documentclass[10pt,a4paper, twocolumn]{article}
\usepackage{graphicx} 
\usepackage[a4paper, margin=0.7in]{geometry}
\usepackage{amsmath}
\usepackage{amssymb}
\usepackage{array}
\usepackage{tocloft}
\usepackage{multirow}
\usepackage{tabularx}
\usepackage{booktabs}
\usepackage{cite}
\usepackage{authblk}
\usepackage[colorlinks=true, linkcolor=blue, citecolor=blue, urlcolor=blue]{hyperref}

\title{\textbf{N\'eel-Order-Driven Large Anomalous Hall Effect in a Metallic Near-Room-Temperature Altermagnet}}

\author{
Banik Rai$^{1,\,*}$,
Nayana Devaraj$^{2}$,
Sandip Kumar Kuila$^{3}$,
Sourav Kanthal$^{1}$,
Matthias Gutmann$^{4}$,
Khokan Bhattacharya$^{5}$,
Jhuma Sannigrahi$^{6}$,
Mayukh Majumder$^{5}$,
Partha Pratim Jana$^{3}$,
Chandra Shekhar$^{7}$,
Claudia Felser$^{7}$,
Awadhesh Narayan$^{2}$,
and Nitesh Kumar$^{1,\,*}$\\
\small
$^{1}$ Department of Condensed Matter and Materials Physics, S. N. Bose National Centre for Basic Sciences, Kolkata-700106, India\\
$^{2}$ Solid State and Structural Chemistry Unit, Indian Institute of Science, Bengaluru-560012, India\\
$^{3}$ Department of Chemistry, Indian Institute of Technology, Kharagpur-721302, India\\
$^{4}$ ISIS Neutron and Muon Source, Science and Technology Facilities Council, Rutherford Appleton Laboratory,
Chilton Didcot OX11 0QX, United Kingdom \\
$^{5}$ Department of Physics, Shiv Nadar Institution of Eminence, Gautam Buddha Nagar, Uttar Pradesh-201314, India \\
$^{6}$ School of Physical Sciences, Indian Institute of Technology Goa, Farmagudi, Goa 403401, India\\
$^{7}$  
Max Planck Institute for Chemical Physics of Solids, Dresden-01187, Germany\\
\vspace{1em}
$^{*}$ Corresponding authors: banikrai87@bose.res.in, nitesh.kumar@bose.res.in
}
\date{}
\begin{document}
\maketitle{}

\section*{Abstract}
Altermagnets offer a route to spontaneous Hall responses without the large stray fields associated with ferromagnetism, yet the experimental realization of a sizable anomalous Hall effect (AHE) in a bulk metallic altermagnet remains elusive. Here, we demonstrate a large spontaneous AHE in MnPtAl, a metallic altermagnetic candidate that orders near room temperature. Combining magnetotransport, magnetization, single-crystal neutron diffraction, and first-principles calculations, we identify the $Cm'c'm$ magnetic structure, which permits an out-of-plane anomalous Hall response.   The Hall signal exhibits hysteretic switching and persists even when the net magnetization vanishes, revealing a contribution beyond conventional magnetization-driven Hall transport. The zero-field Hall conductivity reaches $-44~\Omega^{-1}\,\mathrm{cm^{-1}}$ at 2~K, two to three orders of magnitude larger than the values reported for the semiconducting altermagnets $\alpha$-MnTe and FeS. Decomposition of the Hall response reveals that the spontaneous Hall signal is dominated by N\'eel-order-associated contribution, partially canceled opposing magnetization-dependent contribution. At low temperatures, the anomalous Hall conductivity is nearly independent of the longitudinal conductivity, pointing to a predominantly intrinsic origin, consistent with first-principles calculations that yield a Berry-curvature-driven Hall conductivity of comparable magnitude, which reverses with the N\'eel vector. Our results establish MnPtAl as a metallic Hall-active altermagnet whose spontaneous Hall response is governed predominantly by the N\'eel order.

\section*{Introduction}

The anomalous Hall effect (AHE) is a transverse transport phenomenon that requires broken time-reversal symmetry (TRS), making it a sensitive electrical probe of magnetic order and the underlying electronic structure\cite{xiao_berry_2010,nagaosa_anomalous_2010}. Since magnetization is the most common source of TRS breaking, the AHE has traditionally been associated with the spontaneous magnetization of ferromagnets, where the Hall resistivity is empirically expressed
as\cite{nagaosa_anomalous_2010}
\begin{align}
\rho_{yx}&=\rho_{yx}^\mathrm{O}+\rho_{yx}^\mathrm{A}\nonumber\\
    &=R_0B+\mu_0R_\mathrm{S}M,\label{Eq-1}
\end{align}
where $\rho_{yx}^\mathrm{O}$ and $\rho_{yx}^\mathrm{A}$ are the ordinary and anomalous Hall resistivities, respectively, and $R_0$ and $R_\mathrm{S}$ are the corresponding Hall coefficients. However, the AHE is not restricted to systems with a finite net magnetization. Theoretical predictions\cite{chen2014anomalous,kubler2014non} and subsequent experimental observations of a sizable AHE in the noncollinear
antiferromagnets Mn$_3$Sn\cite{nakatsuji2015large} and Mn$_3$Ge\cite{nayak2016large,kiyohara2016giant} established that magnetic
symmetry, rather than net magnetization, determines whether a spontaneous Hall response is allowed. This realization has opened new avenues for exploring Hall transport in compensated magnetic systems.

More recently, the discovery of altermagnetism has extended this landscape to collinear compensated magnets, which, despite their zero non-relativistic net magnetization, break TRS and exhibit momentum-dependent spin splitting\cite{smejkal2022,mejkal2022,krempasky2024altermagnetic,reimers2024direct}. While this broken TRS provides a necessary condition for an AHE, its occurrence is ultimately determined by the relativistic magnetic symmetry of the system, which is set by the orientation of the N\'eel vector \textbf{L} in collinear altermagnets. The symmetry of the Hall response is conveniently described by the Hall vector $\mathbf{h}=(\sigma_{yz},\sigma_{zx},\sigma_{xy})$, a time-reversal-odd axial vector consisting of the antisymmetric components of the conductivity tensor. A finite AHE is allowed only when the magnetic symmetry allows a nonzero $\mathbf{h}$. In these ``Hall-active" altermagnets, the Hall vector is symmetry-locked to the N\'eel vector, allowing an AHE to emerge from the altermagnetic order itself. Since the magnetization (\textbf{M}) is also a time-reversal-odd axial vector and transforms identically to \textbf{h}, the same magnetic symmetry also permits a weak net magnetization through spin--orbit coupling (SOC). These systems correspond to type-I altermagnets in the classification of Cheong and Huang\cite{cheong2024altermagnetism}, and to the collinear subset of spin--orbit magnets in the oriented-spin-space-group classification of Liu \textit{et al}.\cite{liu2026symmetry} Hall-active altermagnets are particularly attractive for antiferromagnetic spintronics, as they combine spontaneous Hall responses with negligible stray fields. Their ability to generate a finite transverse electrical response from a compensated magnetic state offers a route to electrical readout and detection of antiferromagnetic order, while their collinear magnetic structure is potentially advantageous for robust and fast magnetic dynamics\cite{jungwirth2026altermagnetic, song2025altermagnets,bai2024altermagnetism,devaraj2026altermagnetism}.

Despite this technological promise, experimental demonstrations of sizable AHE in altermagnets remain scarce. The first experimental observation of an AHE in an altermagnet was reported in RuO$_2$ thin films\cite{Feng2022}. However, the AHE in RuO$_2$ is symmetry-forbidden for the ground-state orientation of the N\'eel vector and appears only when large external magnetic fields reorient it. Moreover, the existence of long-range magnetic order in RuO$_2$ remains unsettled\cite{Keler2024,Hiraishi2024}. A spontaneous AHE has since been reported in the semiconducting altermagnets $\alpha$-MnTe and FeS, but with small anomalous Hall conductivities (AHC) of only $\sim0.03$\cite{gonzalez2023} and $\sim0.3~\Omega^{-1}\,\mathrm{cm}^{-1}$\cite{takagi2025spontaneous}, respectively, limited by their low carrier densities. In epitaxial films of the metallic altermagnet candidate Mn$_5$Si$_3$, a spontaneous AHE of 5--20~$\Omega^{-1}\,\mathrm{cm}^{-1}$ was observed\cite{reichlova2024observation}, but the proposed altermagnetic order has not been directly established experimentally and differs from
the magnetic structures determined by neutron diffraction in bulk Mn$_5$Si$_3$\cite{menshikov1990magnetic, gottschilch2012study, biniskos2022complex}. Thus, despite these advances, a bulk metallic Hall-active altermagnet combining a sizable spontaneous AHE with robust magnetic order has remained elusive. 

In this study, we address this gap by demonstrating a large spontaneous AHE in the metallic Hall-active altermagnetic candidate MnPtAl\cite{nomoto2024high,SUN2026418990}, which exhibits magnetic ordering near room temperature at approximately 287 K. We observe a large zero-field AHC reaching $-44~\Omega^{-1}\,\mathrm{cm}^{-1}$ at 2~K, significantly surpassing the values in $\alpha$-MnTe and FeS by up to three orders of magnitude. Our analysis indicates that the zero-field Hall response is dominated by the altermagnetic N\'eel order contribution, with a smaller, opposing contribution arising from the weak net magnetization ($7.0\times10^{-3}~\mu_\mathrm{B}/\mathrm{Mn}$). Furthermore, the scaling of the AHC with the longitudinal conductivity, together with first-principles calculations, points to a predominantly intrinsic, Berry-curvature origin of AHE at low temperatures. The combination of metallic conductivity, a large spontaneous Hall response, and near-room-temperature magnetic ordering makes MnPtAl a promising platform for antiferromagnetic spintronics, particularly for electrical readout of the N\'eel order without requiring a substantial net magnetization.

\section*{Results and Discussion}
\begin{figure*}[!t]
    \centering
    \includegraphics[width=1.0\linewidth]{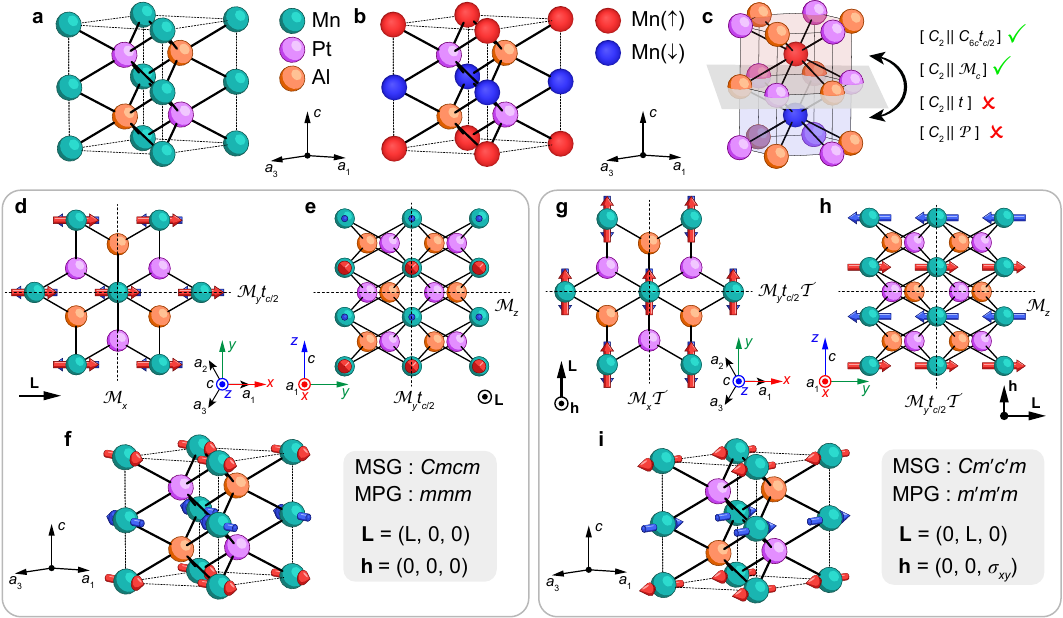}
    \caption{\textbf{Crystal structure, magnetic structure, and symmetry analysis of MnPtAl.} \textbf{a} Crystal structure of MnPtAl crystallizing in the hexagonal Ni$_2$In-type structure (space group $P6_3/mmc$). \textbf{b} Collinear antiferromagnetic structure, in which the Mn moments are aligned ferromagnetically within each basal plane and antiferromagnetically between adjacent planes. The Mn moments lie within the basal plane, although their exact in-plane orientation is not specified. \textbf{c} Non-relativistic spin-space-group symmetry connecting the two opposite-spin Mn sublattices, illustrating the altermagnetic nature of MnPtAl. \textbf{d--f} Symmetry of the magnetic state with the N\'eel vector oriented along the $[2\bar{1}\bar{1}0]$ direction (\textit{x}-axis), corresponding to magnetic space group (MSG) $Cmcm$ and magnetic point group (MPG) $mmm$, which forbid both spontaneous magnetization and the anomalous Hall effect. \textbf{g--i} Symmetry of the magnetic state with the N\'eel vector oriented along the $[01\bar{1}0]$ direction (\textit{y}-axis), corresponding to MSG $Cm'c'm$ and MPG $m'm'm$, which allow a spontaneous magnetization and Hall vector along the $z$ direction, resulting in a finite Hall conductivity component $\sigma_{xy}$.}
    \label{Fig_1_modified}
\end{figure*}

Historically, MnPtAl was regarded as a chemically disordered Pauli paramagnet, with the apparent absence of magnetic order attributed to random occupation of the crystallographic lattice sites\cite{Buschow1984}. A subsequent powder neutron diffraction study, however, established that MnPtAl crystallizes in an ordered hexagonal Ni$_2$In-type structure (space group $P6_3/mmc$; Fig.~\ref{Fig_1_modified}a), where Mn, Pt, and Al occupy the Wyckoff 2a, 2d, and 2c positions, respectively, and exhibits long-range collinear antiferromagnetic order below 290~K\cite{bruck1996magnetic}. The Mn moments are coupled ferromagnetically within each basal plane and antiferromagnetically between adjacent planes (Fig.~\ref{Fig_1_modified}b). Although the moments are known to lie within the basal plane, their exact in-plane orientation has not yet been experimentally resolved. Nevertheless, this collinear magnetic structure is sufficient to establish MnPtAl as an altermagnet within the non-relativistic spin-space-group (SSG) formalism, in which spin and crystallographic symmetries are treated independently\cite{mejkal2022}. A symmetry operation in SSG formalism is represented as $[R_i||R_j]$, where $R_i$ acts on the spin space and $R_j$ acts on the crystallographic space. In MnPtAl, the conventional antiferromagnetic symmetries $[C_2||t]$ and $[C_2||\mathcal{P}]$ are absent because the two opposite-spin Mn sublattices cannot be related by either a lattice translation $t$ or spatial inversion $\mathcal{P}$, owing to the anisotropic arrangement of the nonmagnetic Pt and Al atoms around the Mn sites (Fig.~\ref{Fig_1_modified}c). Instead, the opposite-spin sublattices are connected by the operations $[C_2||C_{6c}t_{c/2}]$ and $[C_2||\mathcal{M}_c]$, where the former combines a crystallographic sixfold screw operation about the \textit{c}-axis ($6_{3}\equiv C_{6c}t_{c/2}$) with the spin inversion $C_2$, while the latter corresponds to crystal reflection through the horizontal mirror plane passing through Pt-Al layer perpendicular to the c-axis combined with the spin inversion $C_2$. These non-relativistic SSG operations establish MnPtAl as an altermagnetic candidate irrespective of the in-plane orientation of the Mn moments. However, the Hall response is governed by the relativistic magnetic symmetry, making the N\'eel-vector orientation within the basal plane a crucial factor.
When SOC is taken into account, the spin and crystallographic degrees of freedom become coupled, and the magnetic symmetry is determined by the orientation of the N\'eel vector, $\mathbf{L}=\mathbf{M}_1-\mathbf{M}_2$, where $\mathbf{M}_1$ and $\mathbf{M}_2$ denote the sublattice magnetization of the two antiparallel Mn moments. Consequently, different in-plane orientations of the N\'eel vector give rise to distinct magnetic symmetries and, hence, markedly different transport responses. As illustrated in Fig.~\ref{Fig_1_modified}d--f, when the Mn moments are aligned along the $a$-axis, i.e., $\langle2\bar{1}\bar{1}0\rangle$ direction, the magnetic structure adopts the magnetic space group (MSG) $Cmcm$, with the corresponding magnetic point group (MPG) $mmm$. The MSG is characterized by two ordinary mirror planes, $\mathcal{M}_x$ and $\mathcal{M}_z$, together with a glide mirror, $\mathcal{M}_yt_{c/2}$, where the Cartesian axes $x$, $y$, and $z$ are defined such that $x\,||\,a_1\big([2\bar{1}\bar{1}0]\big)$, $y\,||\,[01\bar{1}0]$, and $z\,||\, c\,\big([0001]\big)$. A time-reversal-odd axial vector (such as \(\mathbf{h}\) or \(\mathbf{M}\)) remains invariant under reflection through an ordinary mirror plane when perpendicular to it, but reverses sign when parallel to it. Since translational operations do not affect axial vectors, the glide component of $\mathcal{M}_yt_{c/2}$ imposes no additional constraint on this symmetry rule. Consequently, the three mutually orthogonal mirror symmetries of the MPG $mmm$ forbid both a spontaneous magnetization and an anomalous Hall response. Rotating the N\'eel vector by $90^\circ$ (or, equivalently, by $-30^\circ$ owing to the hexagonal symmetry) within the basal plane aligns the Mn moments along the $y$-axis (Fig.~\ref{Fig_1_modified}g--i). The resulting magnetic structure adopts the MSG $Cm'c'm$, with the corresponding MPG $m'm'm$. This MSG is characterized by one ordinary mirror plane, $\mathcal{M}_z$; one magnetic mirror plane, $\mathcal{M}_x\mathcal{T}$; and one magnetic glide mirror plane, $\mathcal{M}_y t_{c/2}\mathcal{T}$. A magnetic mirror, which combines spatial reflection with time reversal, acts oppositely to an ordinary mirror on a time-reversal-odd axial vector, i.e., it preserves the vector component parallel to the mirror plane while reversing the component perpendicular to it. Accordingly, the combined symmetry constraints imposed by the generalized mirrors of $Cm'c'm$ now allow a time-reversal-odd axial vector along the \textit{z}-direction. Consequently, both the spontaneous magnetization and the Hall vector are symmetry-allowed along the $z$-direction, permitting a finite Hall conductivity component $\sigma_{xy}$ while enforcing $\sigma_{yz}=\sigma_{zx}=0$.

\begin{figure*}[!t]
    \centering
    \includegraphics[width=1.0\linewidth]{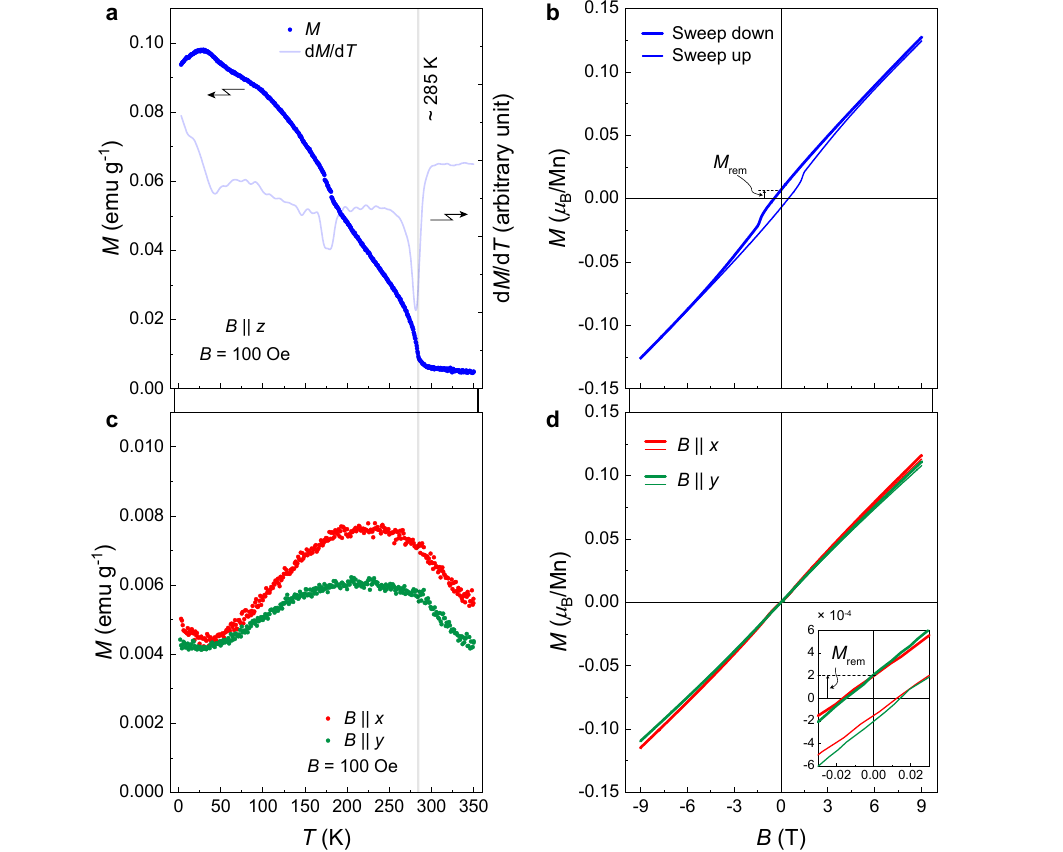}
    \caption{\textbf{Temperature and magnetic-field dependence of the magnetization of MnPtAl.} \textbf{a} Temperature dependence of the magnetization $M$ and its temperature derivative $\mathrm{d}M/\mathrm{d}T$ measured under a magnetic field of $B=100$ Oe applied along the $z$-axis. The anomaly near $285$ K corresponds to the magnetic transition. \textbf{b} Field-dependent magnetization at 2~K for magnetic field applied along the \textit{z}-axis, showing a hysteresis loop with remanent magnetization $M_{\mathrm{rem}}\approx7.0\times10^{-3}~\mu_\mathrm{B}/\mathrm{Mn}$. \textbf{c} Temperature dependence of the magnetization measured under $B=100$ Oe applied along the $x$- and $y$-axes, revealing a small in-plane anisotropy with a larger susceptibility along $x$. \textbf{d} Field-dependent magnetization for magnetic fields applied along the $x$- and $y$-axes. The inset highlights the low-field region, revealing a tiny remanent magnetization $M_{\mathrm{rem}}\approx2.0\times10^{-4}\mu_\mathrm{B}/\mathrm{Mn}$. The slight non-closure of the two field-sweep branches at $+9$~T ($\approx3.0\times10^{-3}~\mu_\mathrm{B}/\mathrm{Mn}$) is observed for all field orientations and is therefore attributed to an instrumental artifact of the PPMS-VSM measurement.}
    \label{Fig_2_modified}
\end{figure*} 

Recent theoretical reports predict the $Cm'c'm$ MSG to be the magnetic ground state of MnPtAl\cite{nomoto2024high,SUN2026418990}. To experimentally investigate the magnetic structure, we performed single-crystal neutron diffraction measurements with unpolarized neutrons. The experiment confirms the collinear antiferromagnetic arrangement of Mn moments within the basal plane with zero propagation vector (see SI). However, it does not unambiguously distinguish between the two candidate MSG's $Cmcm$ and $Cm'c'm$, owing to the presence of crystallographically equivalent in-plane magnetic domains (see SI). As these two magnetic configurations allow distinct macroscopic magnetic responses, we further performed temperature- and field-dependent magnetization measurements along different crystallographic directions to determine the N\'eel-vector orientation. The temperature-dependent magnetization measured with an applied field of 100 Oe along the $z$-axis (Fig.~\ref{Fig_2_modified}a) exhibits a clear magnetic transition at $\sim285$ K, consistent with the onset of antiferromagnetic ordering~\cite{bruck1996magnetic}. More importantly, the corresponding field-dependent magnetization at 2 K (Fig.~\ref{Fig_2_modified}b) reveals a distinct hysteresis loop, characterized by non-overlapping opposite field-sweep branches and a remanent magnetization of $\sim7.0\times10^{-3}~\mu_\mathrm{B}/\mathrm{Mn}$. The finite remanent magnetization observed along the $z$-axis provides experimental evidence for the weak ferromagnetic component associated with the $Cm'c'm$ magnetic structure.  

We next examined the in-plane magnetic response to further distinguish between the two candidate magnetic configurations. The temperature-dependent magnetization measured under the same applied field of 100 Oe (Fig.~\ref{Fig_2_modified}c) reveals a small but systematic anisotropy, with the magnetization consistently larger for $B||x$ than for $B||y$. The higher magnetic susceptibility along the $x$-axis suggests that the N\'eel vector preferentially aligns along the $y$-axis ($Cm'c'm$ MSG). Consistent with this behavior, the corresponding $M$--$B$ curves measured at 5 K (Fig.~\ref{Fig_2_modified}d) exhibit nearly linear field dependence, with negligible hysteresis and only tiny remanent magnetizations of $\sim 2.0 \times10^{-4}~\mu_\mathrm{B}/\mathrm{Mn}$ for both in-plane field directions. These values are more than an order of magnitude smaller than the remanent magnetization observed for $B||z$. The magnetic symmetry of the $Cm'c'm$ configuration forbids a spontaneous magnetization within the basal plane. Accordingly, the small residual remanence observed for the in-plane field orientations is unlikely to represent an intrinsic in-plane magnetic moment. Instead, it most likely originates from slight sample misalignment during the experiment, which introduces a small $c$-axis field component and thereby detects the spontaneous magnetization associated with the $B||c$ configuration. Thus, the finite out-of-plane remanence, together with the in-plane susceptibility anisotropy, provides compelling evidence in favor of the $Cm'c'm$ magnetic structure with the N\'eel vector preferentially oriented along the $y$-axis. 

\begin{figure*}[!t]
    \centering
    \includegraphics[width=1.0\linewidth]{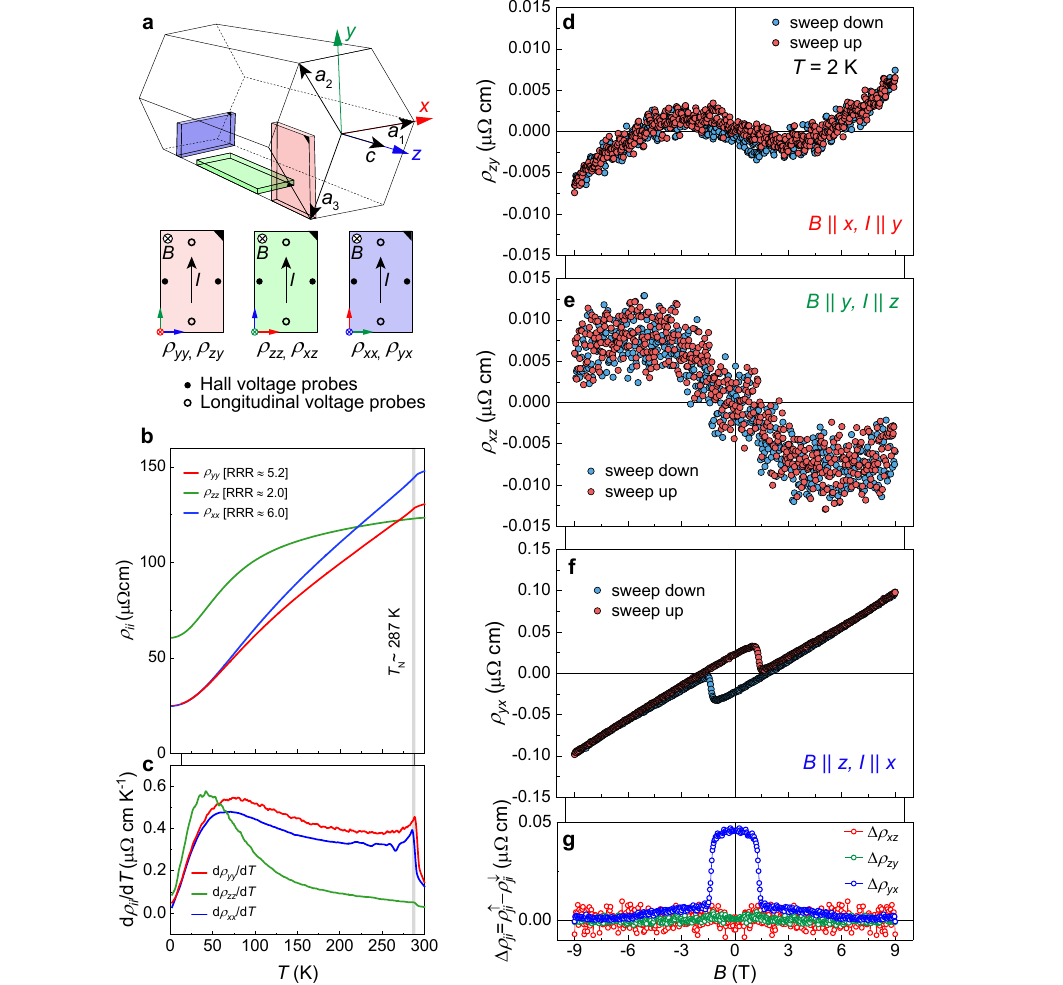}
    \caption{\textbf{Electrical transport properties of MnPtAl.} \textbf{a} Crystal orientation and the three measurement configurations, with the corresponding bar geometries, current and field directions, and contact arrangements. \textbf{b} Temperature dependence of the diagonal (longitudinal) resistivity components $\rho_{ii}$ ($i=x,y,z$), with the corresponding residual-resistivity ratios (RRR) indicated. \textbf{c} Corresponding temperature derivatives $\mathrm{d}\rho_{ii}/\mathrm{d}T$, locating the antiferromagnetic transition at $T_\mathrm{N}\approx 287$ K (grey vertical line). \textbf{d--f} Magnetic-field dependence of the off-diagonal (Hall) resistivity components $\rho_{zy}$, $\rho_{xz}$, and $\rho_{yx}$, respectively, measured at $T=2$ K for the indicated field directions. Note the ten-times larger vertical scale in (\textbf{f}). \textbf{g} Difference between the opposite field-sweep branches, $\Delta\rho_{ji}=\rho_{ji}^{\uparrow}-\rho_{ji}^{\downarrow}$. Only $\rho_{yx}$ is hysteretic, as required by the $Cm'c'm$ magnetic symmetry.}
    \label{Fig_3_modified}
\end{figure*}

Figure~\ref{Fig_3_modified}a illustrates the crystal geometry and the measurement configurations used to investigate the longitudinal and transverse transport properties along different crystallographic directions. The temperature-dependent longitudinal resistivities measured along the three cartesian directions, shown in Fig.~\ref{Fig_3_modified}b, confirm the metallic nature of MnPtAl, with all components decreasing upon cooling. A distinct change in slope is observed near the magnetic transition, which is more clearly resolved in the corresponding temperature derivatives presented in Fig.~\ref{Fig_3_modified}c. The transition occurs at $\sim287$ K, providing a more reliable estimate of the N\'eel temperature in the absence of an external magnetic field.  Figures~\ref{Fig_3_modified}d--f show the field-dependent Hall resistivities $\rho_{zy}$, $\rho_{xz}$, and $\rho_{yx}$, respectively, measured at 2~K in the three configurations illustrated in Fig.~\ref{Fig_3_modified}a. The  $\rho_{zy}$ and $\rho_{xz}$ exhibit a non-linear field dependence with no discernible hysteresis between the opposite field-sweep branches, indicating multiband charge transport without an anomalous Hall contribution, consistent with the symmetry-forbidden AHE for these resistivity components. In contrast, $\rho_{yx}$ exhibits clear hysteresis with a distinct loop formation between the opposite field-sweep branches, clearly distinguishing it from the other two Hall components. This behavior is further highlighted in Fig.~\ref{Fig_3_modified}g, which plots the difference between the opposite field-sweep branches, $\Delta\rho_{ji}=\rho_{ji}^{\uparrow}-\rho_{ji}^{\downarrow}$. A pronounced finite contribution is observed only for $\rho_{yx}$, providing direct evidence of an AHE in this configuration.  The Hall conductivity, calculated using $\sigma_{xy} \approx {\rho_{yx}}/{ \rho_{xx}^2}$ ($\rho_{yx}\ll\rho_{xx},~\rho_{yy}\approx\rho_{xx}$), yields a zero-field value of  $\approx-44$~$\Omega^{-1}\,\mathrm{cm}^{-1}$ at 2~K. This value significantly exceeds those reported for prototype Hall-active altermagnets such as $\alpha$-MnTe\cite{gonzalez2023} and FeS\cite{takagi2025spontaneous}, and is comparable to the non-collinear antiferromagnet Mn$_3$Sn\cite{nakatsuji2015large}. Although the canting-induced net magnetization can, in principle, contribute to the AHE through its associated Berry curvature, the Hall response in MnPtAl cannot be attributed solely to the magnetization and requires an additional contribution associated with the underlying altermagnetic N\'eel order, which dominates the zero-field  Hall response.

\begin{figure*}[!t]
    \centering
    \includegraphics[width=1.0\linewidth]{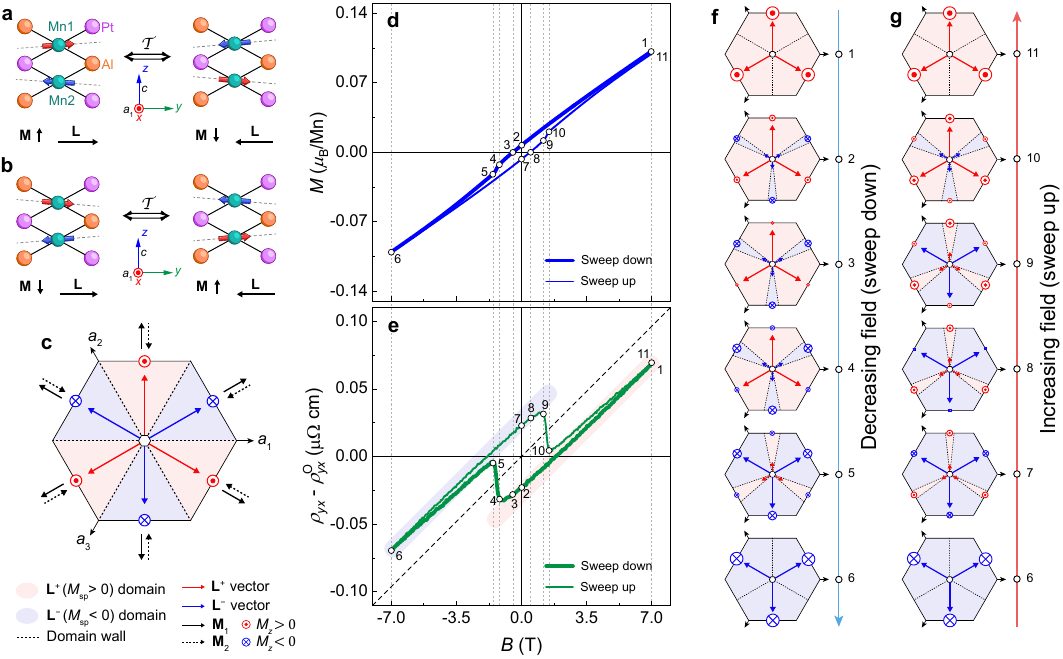}
    \caption{\textbf{Spin-canting configurations and field evolution of the magnetization, Hall resistivity, and magnetic domain configurations.} \textbf{a,\,b} The two spin-canting configurations permitted by $Cm'c'm$, with the canting toward the Pt--Mn--Pt (\textbf{a}) and Al--Mn--Al (\textbf{b}) bonds, each shown with its time-reversed partner. In both cases, reversing $\mathbf{L}$ reverses $M_{\mathrm{sp}}$. \textbf{c} The six symmetry-related in-plane orientations of $\mathbf{L}$, viewed along the $c$-axis, forming the two domain families $\mathbf{L}^{+}$ and $\mathbf{L}^{-}$, each comprising three $120^\circ$-related variants. The configuration shown corresponds to the canting arrangement in \textbf{a}. \textbf{d,\,e} Field dependence of the magnetization and background-subtracted Hall resistivity $\rho_{yx}-\rho_{yx}^{\mathrm{lin}}$, respectively, over a complete field cycle at 2~K. The numbered points mark the magnetic configurations illustrated in (\textbf{f}) and (\textbf{g}). \textbf{f,\,g} Schematic evolution of the magnetic domains during decreasing (\textbf{f}) and increasing (\textbf{g}) field sweeps, respectively. The red and blue shaded regions represent the $\mathbf{L}^{+}$ and $\mathbf{L}^{-}$ domain populations, respectively. The $\odot$ and $\otimes$ symbols denote positive and negative out-of-plane magnetization components ($M_z$) of the Mn sublattices, respectively; their sizes are proportional to $|M_z|$ (not to scale).}
    \label{Fig-4}
\end{figure*}

Figure~\ref{Fig-4}a,\,b illustrate the two possible spin-canting configurations and their corresponding time-reversed partners. The weak ferromagnetic component may develop either toward the Pt--Mn--Pt bond (Fig.~\ref{Fig-4}a) or toward the Al--Mn--Al bond (Fig.~\ref{Fig-4}b), with the energetically preferred configuration determined by the underlying single-site anisotropy. In either case, time reversal operation reverses the N\'eel vector and the canting simultaneously, so that the spontaneous magnetization $M_\mathrm{sp}$, and with it the Hall vector, is rigidly locked to the N\'eel order. The two configurations differ only in the sense of this locking, i.e., which sign of $M_\mathrm{sp}$ accompanies a given direction of $\mathbf{L}$. Figure~\ref{Fig-4}c illustrates the six symmetry-related in-plane orientations of the N\'eel vector and their corresponding spontaneous magnetization components along the $z$-axis, drawn for the canting configuration of Fig.~\ref{Fig-4}a. The six orientations thus fall into two sets of three $120^\circ$-related variants that share the same sign of $M_{\mathrm{sp}}$, denoted $\mathbf{L}^{+}$ ($M_{\mathrm{sp}}>0$) and $\mathbf{L}^{-}$ ($M_{\mathrm{sp}}<0$); the opposite canting sense would simply interchange these labels. The two sets are related by time-reversal, which reverses both \textbf{L} and $M_{\mathrm{sp}}$. Equivalently, they are connected by a $\pm60^\circ$ in-plane rotation of $\mathbf{L}$ to an adjacent $\langle10\bar{1}0\rangle$ direction, achieved by the combined action of time reversal and the sublattice-exchanging $6_3$ screw operation about the $z$-axis. Both transformations reverse the associated Hall vector and hence the sign of $\sigma_{xy}$, whereas the three $120^\circ$-related variants within each set yield identical $\sigma_{xy}$ and cannot be distinguished by a field applied along $z$. Accordingly, $\mathbf{L}^{+}$ and $\mathbf{L}^{-}$ are used here to distinguish domains by the sign of their spontaneous magnetization and associated Hall response, irrespective of their specific in-plane N\'eel-vector orientation.

Figure~\ref{Fig-4}d,\,e compare the field-dependent magnetization with the Hall resistivity after subtraction of the ordinary contribution, $\rho_{yx}-\rho_{yx}^{\mathrm{O}}$, both measured at 2~K. The ordinary term was approximated as $\rho_{yx}^{\mathrm{O}}=R_0B$, with $R_0$ estimated from the high-field slope of $\rho_{zy}$ (see SI), a component in which no AHE contribution is symmetry-allowed. Although the ordinary Hall coefficient in an anisotropic multiband metal can depend on the field direction, it is expected to be of comparable magnitude across different measurement geometries as the same carriers contribute to the Hall response. This provides a reasonable estimate of $R_0$ for the $\rho_{yx}$ geometry. The approximation is further supported by the nearly identical Hall coefficients for $\rho_{yx}$ and $\rho_{zy}$ obtained in the paramagnetic phase (see SI), where the Hall response is purely ordinary. Moreover, $R_0B$ accounts for only $\sim$10\% of the high-field slope of $\rho_{yx}$ and is negligible at the fields where $M=0$, so this approximation does not affect the conclusions drawn below. In a conventional magnetization-driven AHE, the Hall response scales with the magnetization, vanishing when the magnetization becomes zero during the field-sweep cycle. In contrast, the ordinary-subtracted Hall resistivity of MnPtAl remains large even at the fields where the magnetization vanishes (points 3 and 8 in Fig.~\ref{Fig-4}d,\,e), revealing a clear breakdown of the conventional magnetization scaling described by Eq.~(\ref{Eq-1}). To show that the Hall response is intrinsically linked to the N\'eel order, we examine the possible field evolution of magnetic domains and spin canting during a complete magnetic-field cycle, schematically illustrated in Fig.~\ref{Fig-4}f,\,g.

Upon cooling through $T_\mathrm{N}$ in zero field, different regions of the crystal order independently into energetically degenerate states, resulting in a multidomain state. In contrast to ferromagnets, the magnetostatic energy associated with a spontaneous moment of only $\sim 10^{-3}\,\mu_\mathrm{B}$/Mn is negligible, so the domain configuration is governed by nucleation during ordering, defects, and strain rather than by stray-field minimization. When a magnetic field is applied along $z$, the $\mathbf{L}^{+}$ domain, with its spontaneous magnetization parallel to the applied field, becomes energetically favorable. At sufficiently high fields, domain-wall motion drives the sample toward a predominantly single-domain $\mathbf{L}^{+}$ state (Fig.~\ref{Fig-4}f,\,g), although a small fraction of strongly pinned $\mathbf{L}^{-}$ domains may persist. In the dominant $\mathbf{L}^{+}$ domain, the applied field further tilts both Mn sublattice moments toward $z$, superimposing a field-induced magnetization on the spontaneous canting. This produces an enhanced net magnetization together with a finite Hall response (point 1 in Fig.~\ref{Fig-4}d,\,e). The accompanying reduction in the magnitude of the N\'eel vector is negligible. The field-induced magnetization ($\sim0.13~\mu_\mathrm{B}$/Mn at 9 T) corresponds to a tilt of only $\sim2^\circ$ for an ordered moment of $\sim3.7~\mu_\mathrm{B}$/Mn, reducing $|\mathbf{L}|$ by less than 0.1\,\%. Phenomenologically, the measured magnetization can be expressed as $M(B)=M_{\mathrm{sp}}+M_{\mathrm{ind}}(B)$, where $M_{\mathrm{sp}}$ is the spontaneous magnetization associated with intrinsic canting and $M_{\mathrm{ind}}(B)\simeq\chi_{zz}B$ is the field-induced contribution. Since $\chi_{zz}$ is even under time reversal, it is identical for the two time-reversed domain states and does not contribute to their relative energy difference.

Upon reducing the field to zero (point 2 in Fig.~\ref{Fig-4}d,\,f), the field-induced contribution vanishes, leaving the remanent magnetization. Owing to strong domain-wall pinning at low temperature, the minority $\mathbf{L}^{-}$ domain fraction is expected to remain small as the field is reduced, leaving a predominantly $\mathbf{L}^{+}$ domain configuration at zero field. The remanent magnetization, $M_{\mathrm{rem}}=(f^{+}-f^{-})M_{\mathrm{sp}}$, where $f^{\pm}$ are the volume fractions of the $\mathbf{L}^\pm$ domains, therefore provides an estimate (strictly, a lower bound) of $M_{\mathrm{sp}}$, corresponding to a canting angle of only $\approx0.1^\circ$. This predominantly $\mathbf{L}^{+}$ configuration also determines the evolution of the Hall response during field reversal. Between points 1 and 3, while the sample remains predominantly in the $\mathbf{L}^{+}$ state (red-shaded region in Fig.~\ref{Fig-4}e), the ordinary-subtracted Hall resistivity varies nearly linearly with field, approximately parallel to the dashed line. This linear background represents the non-hysteretic, field-induced magnetization contribution to the Hall response. The vertical offset from this line corresponds to the spontaneous Hall resistivity of the $\mathbf{L}^{+}$ state, comprising the N\'eel-order contribution and the term proportional to $(f^{+}-f^{-})M_{\mathrm{sp}}$. At zero field, the measured Hall resistivity lies close to this offset. The small difference is consistent with a slight increase in the minority $\mathbf{L}^{-}$ domain fraction as the field is reduced, which diminishes both spontaneous contributions in proportion to $(f^{+}-f^{-})$. 

As the field is reversed, $M_{\mathrm{ind}}$ progressively compensates the net spontaneous magnetization. The minority $\mathbf{L}^{-}$ fraction may continue to grow slightly through domain-wall motion, but wall pinning, together with the in-plane anisotropy barrier separating the $\mathbf{L}^{+}$ and $\mathbf{L}^{-}$ orientations, prevents any substantial reversal at these fields. The net magnetization therefore decreases continuously and vanishes at the compensation field, $M_{\mathrm{ind}}=-(f^{+}-f^{-})M_{\mathrm{sp}}$ (point~3 in Fig.~\ref{Fig-4}d,\,f), while the $\mathbf{L}^{+}$ domains remain in the majority. Here the magnetization-dependent term vanishes entirely, and the Hall resistivity, $\approx-0.025~\mu\Omega\,$cm, directly measures the N\'eel-order contribution. Upon further increasing the reverse field, the net magnetization becomes negative (point 4 in Fig.~\ref{Fig-4}d), whereas the magnitude of the Hall response increases further(point 4 in Fig.~\ref{Fig-4}f), contrary to the behavior expected for a purely magnetization-driven effect. The Hall response is thus governed not (solely) by the net magnetization but by the predominant N\'eel-order configuration, which retains its $\mathbf{L}^{+}$ character throughout this continuous evolution.

Although the $\mathbf{L}^{+}$ domain remains predominant during this field reversal, it is no longer the thermodynamic ground state for $B<0$, where the $\mathbf{L}^{-}$ domain is energetically favored. Since the two domain states have identical magnetic susceptibility, their energy difference arises solely from the Zeeman coupling to the spontaneous magnetization. The $\mathbf L^+$ domain therefore persists as a metastable configuration, stabilized by magnetic anisotropy and domain-wall pinning. As the negative field increases, the Zeeman bias progressively favors the $\mathbf L^-$ state, providing sufficient driving force to depin the walls surrounding the existing $\mathbf{L}^-$ regions. The resulting rapid expansion of $\mathbf L^-$ domains produces the magnetization jump between points 4 and 5 in Fig.~\ref{Fig-4}d, marking the onset of an avalanche-like reversal of the domain population. The concomitant jump in the ordinary-subtracted Hall resistivity (Fig.~\ref{Fig-4}e) reflects the reversal of the Hall response as the predominant N\'eel-domain configuration changes from $\mathbf L^+$ to $\mathbf L^-$. At higher negative fields, the remaining $\mathbf L^+$ regions progressively convert into $\mathbf L^-$ domains through further domain-wall motion, resulting in a more gradual evolution of the magnetization and the Hall response. This extended switching process is consistent with a distribution of local pinning strengths across the sample. At point 6, the sample reaches a predominantly $\mathbf L^-$ configuration, with the magnetization and Hall response  attaining the values of the time-reversed counterpart of point 1.

During the subsequent increasing-field sweep (Fig.~\ref{Fig-4}g), the domain evolution is reversed. Starting from a predominantly \(\mathbf L^-\) state at large negative fields (point 6), the field-induced magnetization first compensates the net spontaneous contribution (point 8). As the field becomes positive, the \(\mathbf L^+\) domain becomes energetically favored, and its expansion through domain-wall depinning reverses the domain population (points 9 and 10). This produces the corresponding switching features in the magnetization and Hall resistivity, eventually restoring a predominantly \(\mathbf L^+\) configuration at large positive fields (point 11).

These observations demonstrate that the Hall response of MnPtAl cannot be described by the conventional magnetization scaling of Eq~\ref{Eq-1}. An additional contribution, $\rho_{yx}^{\mathrm{L}}$, locked to the altermagnetic N\'eel order, is therefore required. We accordingly extend Eq.~\ref{Eq-1} as
\begin{align}
  \rho_{yx} &= \rho_{yx}^{\mathrm{O}} + \rho_{yx}^{\mathrm{M}} + \rho_{yx}^{\mathrm{L}}\nonumber \\
  &=R_0B+\mu_0R_\mathrm{S}M+\rho_{yx}^{\mathrm{L}},
\end{align}
where $\rho_{yx}^{\mathrm{M}}=\mu_0R_\mathrm{S}M$ denotes the AHE contribution scaling with the net magnetization and $\rho_{yx}^{\mathrm{L}}$ the AHE contribution associated with the N\'eel order. We note that, by symmetry, the N\'eel vector and the spontaneous magnetization transform identically and are locked to the same domain state, so that a symmetry-based separation of the two is not possible. We therefore distinguish the two terms by their dependence on the net magnetization. $\rho^\mathrm{M}_{yx}$ is taken to be proportional to the total measured magnetization, treating the spontaneous and field-induced moments alike, since both correspond to the same uniform canting of the Mn moments along $z$; $\rho^{\mathrm{L}}_{yx}$ is the Hall response that remains, for a given N\'eel order, when the net magnetization vanishes.

To decompose the Hall response into these individual contributions, we make the following assumptions. (i) The ordinary Hall coefficient, $R_0$, is assumed to be field-independent and is estimated from the high-field slope of $\rho_{zy}$, yielding $R_0=(1.50\pm0.18)\times10^{-5}~\mathrm{cm^{3},C^{-1}}$. This approximation was also adopted in the analysis of Fig.~\ref{Fig-4}e. Since $\rho_{zy}$ is an order of magnitude smaller than $\rho_{xy}$, deviations from this assumption, including a possible field dependence of $R_0$, are expected to have a comparatively minor effect on the decomposition (see SI). (ii) Given the small magnetoresistance ($\approx1.3\,\%$ at 9~T; see SI), $R_\mathrm{s}$ is taken as field independent. (iii) In the high-field regime, where the sample is in a predominantly single-domain state, the N\'eel-order contribution, $\rho_{yx}^{\mathrm{L}}$, is assumed to be field independent. Under these assumptions, $R_\mathrm{S}$ at each temperature is obtained from the high-field slopes of $\rho_{yx}$ and $M$
\begin{equation}
  R_\mathrm{s} = \left(\frac{\mathrm{d}\rho_{yx}}{\mathrm{d}B}-R_0\right)
  \Big/\mu_0\frac{\mathrm{d}M}{\mathrm{d}B}.
  \label{Eq-Rs}
\end{equation}

\begin{figure*}[!t]
    \centering
    \includegraphics[width=1.0\linewidth]{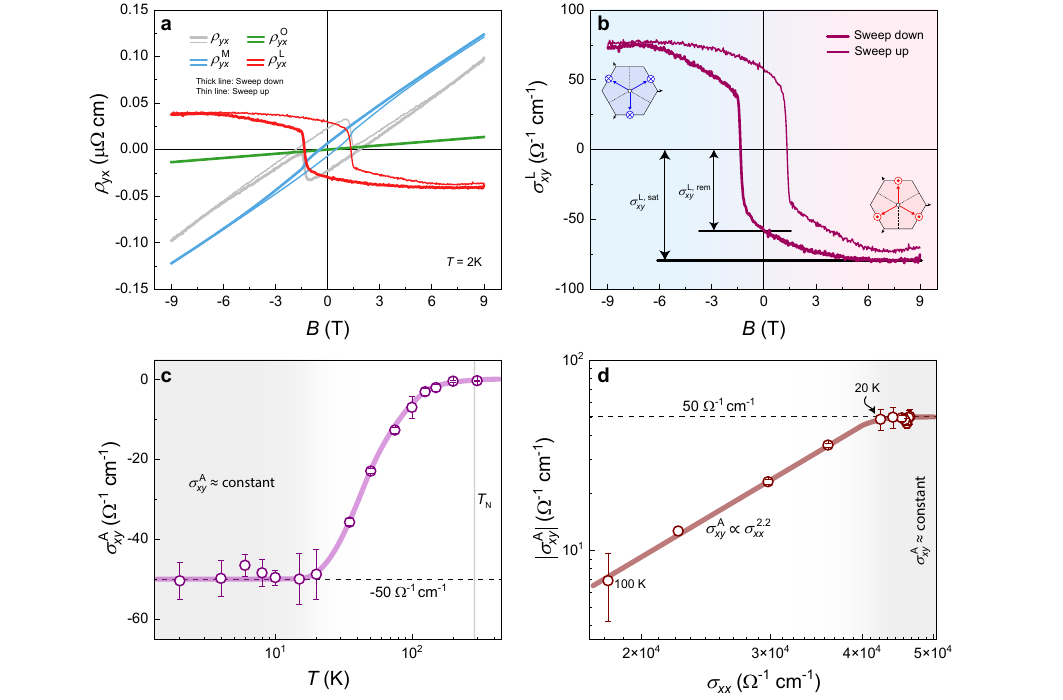}
    \caption{\textbf{Decomposition of the Hall response into individual contributions and the scaling of the anomalous Hall conductivity.} \textbf{a}~Hall resistivity $\rho_{yx}$ (grey) at $T=2$~K, decomposed into the ordinary term $\rho_{yx}^{\mathrm{O}}$ (green), the magnetization-dependent term $\rho_{yx}^{\mathrm{M}}$ (blue) and the N\'eel-order-dependent term $\rho_{yx}^{\mathrm{L}}$ (red).  Thick and thin lines represent field sweeps from $+9$ to $-9$~T and from $-9$ to $+9$~T, respectively.  \textbf{b}~N\'eel-order contribution to the Hall conductivity, $\sigma_{xy}^{\mathrm{L}}\approx\rho_{yx}^{\mathrm{L}}/\rho_{xx}^{2}$ at 2~K, with saturation ($\sigma_{xy}^{\mathrm{L,\,sat}}$) and remanent ($\sigma_{xy}^{\mathrm{L,\,rem}}$) values indicated. Insets show the corresponding N\'eel-vector/domain configurations. The slight non-closure of the field-sweep branches at $+9$~T originates from the magnetization data (Fig.~\ref{Fig_2_modified}b) and is consequently reflected in $\rho_{yx}^{\mathrm{L}}$ and $\sigma_{xy}^{\mathrm{L}}$ through the subtraction of $\rho_{yx}^{\mathrm{M}}$.  \textbf{c}~Temperature dependence of the anomalous Hall conductivity $\sigma_{xy}^{\mathrm{A}}\approx\rho_{xy}^{\mathrm{A}}/\rho_{xx}^{2}$, where $\rho_{xy}^{\mathrm{A}}$ is the zero-field intercept of linear fits to $\rho_{yx}(B)$ between 6 and 9~T, averaged over both field directions. Error bars combine the fit uncertainty and the spread between the 6--9, 7--9 and 8--9~T fit windows. \textbf{d}~$|\sigma_{xy}^{\mathrm{A}}|$ versus $\sigma_{xx}$ on logarithmic axes (2--100~K). Below $\sim20$~K, $\sigma_{xy}^{\mathrm{A}}$ is approximately constant (shaded); between 20 and 100~K it follows $\sigma_{xy}^{\mathrm{A}}\propto\sigma_{xx}^{2.2}$. Solid lines in (\textbf{c}) and (\textbf{d}) are guides to the eye; dashed lines mark the low-temperature plateau.}
    \label{Fig_5}
\end{figure*}

The N\'eel-order contribution, $\rho_{yx}^{\mathrm{L}}$, is then obtained as the residual after subtracting the ordinary and magnetization-scaled contributions.  At 2 K, we obtain $R_\mathrm{s}=(3.63\pm0.10)\times10^{-2}~\mathrm{cm}^3\,\mathrm{C}^{-1}$, and the resulting decomposition of the Hall resistivity is shown in Fig.~\ref{Fig_5}a. The magnetization-dependent term, $\rho_{yx}^{\mathrm{M}}$, accounts for most of the field dependence and grows with field as the canting is enhanced. The N\'eel-order-dependent term, $\rho_{yx}^{\mathrm{L}}$, which has the opposite sign to $\rho_{yx}^{\mathrm{M}}$, dominates at zero field and is nearly constant in the high-field regime. The corresponding field dependence of the N\'eel-order contribution to the Hall conductivity is shown in Fig.~\ref{Fig_5}b. It reaches $\sigma_{xy}^{\mathrm{L,\,sat}} \approx -75~\Omega^{-1}\mathrm{cm}^{-1}$ at high fields and $\sigma_{xy}^{\mathrm{L,\,rem}} \approx -57~\Omega^{-1}\mathrm{cm}^{-1}$ at remanence. The magnetization contribution at remanence, $\sigma_{xy}^{\mathrm{M,\,rem}} = S_\mathrm{H}M_\mathrm{rem} \approx 13~\Omega^{-1}\,\mathrm{cm}^{-1}$, is substantially smaller than $\sigma_{xy}^{\mathrm{L,\,rem}}$ and the two contributions together reproduce the measured zero-field Hall conductivity of $-44~\Omega^{-1}\mathrm{cm}^{-1}$. The decrease of $|\sigma_{xy}^{\mathrm{L}}|$ by approximately 24\% between high field and remanence indicates a residual minority-domain fraction at zero field. Given the assumptions involved, we regard the decomposition as semi-quantitative. Its central conclusion, however, is robust. At remanence, $R_0$ does not enter, and $\sigma_{xy}^{\mathrm{L,\,rem}} = \sigma_{xy}(0) - \mu_0R_\mathrm{S}M_\mathrm{rem}$ remains negative and dominant for any positive $R_\mathrm{S}$, establishing that the zero-field Hall response of MnPtAl is governed primarily by the N\'eel order, whereas the magnetization-dependent contribution grows with field and dominates at high fields.

\begin{figure*}[t]
    \centering
    \includegraphics[width=1.0\linewidth]{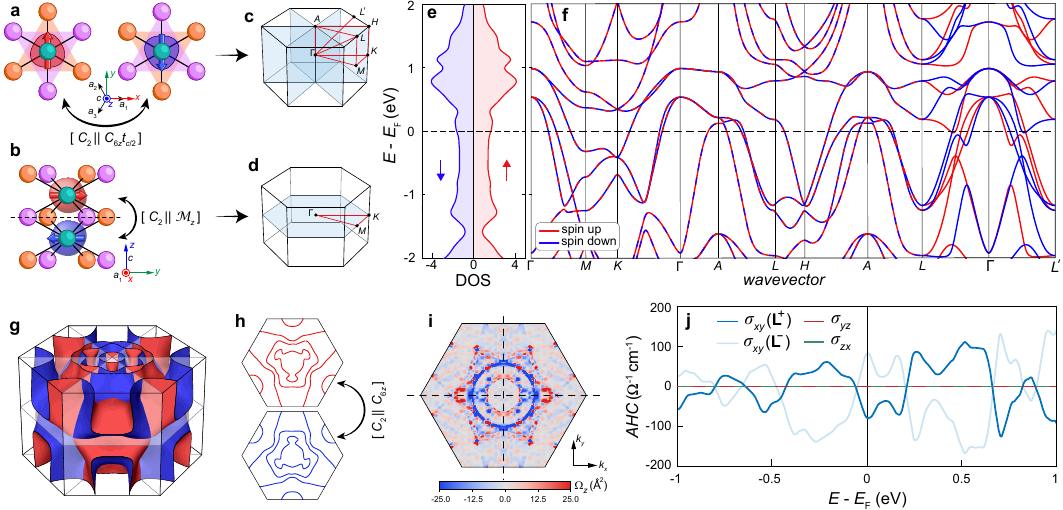}
    \caption{\textbf{Electronic structure and intrinsic anomalous Hall conductivity (AHC) of MnPtAl.} \textbf{a,\,b} Non-relativistic Spin-space-group (SSG) operations connecting the opposite-spin Mn sublattices. Isosurfaces show the magnetization density of the two sublattices; for clarity, the magnetization density in a plane 0.45~\AA~above the Mn layer is shown in (\textbf{a}). \textbf{c,\,d} The spin-degenerate nodal planes generated by the SSG operations in the Brillouin zone.  \textbf{e} Spin-resolved density of states (DOS), showing exact compensation of the two spin channels. \textbf{f} Spin-resolved band structure. Bands are degenerate within the nodal planes and spin split away from them, with the splitting reversing sign across a plane (compare $L$--$\Gamma$ and $\Gamma$--$L'$). \textbf{g} Spin-resolved Fermi surface, displaying the characteristic $g$-wave pattern. \textbf{h} Fermi-surface cross-section at $k_z=0.5\pi/c$, with the opposite-spin sheets related by $[C_2\|C_{6z}]$. \textbf{i} Distribution of the Berry curvature component $\Omega_z$ in the $k_z=0.5\pi/c$ plane. The distribution is symmetric about both $k_x$ and $k_y$ axes. \textbf{j} Calculated AHC as a function of Fermi energy for the two opposite N\'eel-vector orientations ($\mathbf{L}^+$ and $\mathbf{L}^-$), showing the reversal of $\sigma_{xy}$ upon N\'eel-vector reversal, while $\sigma_{yz}$ and $\sigma_{zx}$ vanish identically.}
    \label{Fig_6}
\end{figure*}

Figure~\ref{Fig_5}c shows the temperature dependence of the AHC. To obtain the AHC associated with the single-domain state, $\sigma_{xy}^{\mathrm{A}}$ was determined by extrapolating linear fits to $\sigma_{xy}(B)$ in the high-field range of 6--9~T to $B=0$, where the applied field drives the system into a predominantly single-domain configuration. This approach avoids the multidomain state at low fields, where partial cancellation between oppositely oriented domains would underestimate the AHC. Below $\sim20$~K, $\sigma_{xy}^{\mathrm{A}}$ remains nearly temperature independent at $\approx-50~\Omega^{-1}\,\mathrm{cm^{-1}}$, while $\sigma_{xx}$ decreases by approximately 10\% between 2 and 20~K (see SI). Above 20~K, $\sigma_{xy}^{\mathrm{A}}$ decreases rapidly, falling to $\approx-7~\Omega^{-1}\,\mathrm{cm^{-1}}$ at 100~K. This decrease is considerably faster than that of the ordered Mn moment, which retains $\sim80\,\%$ of its low-temperature value at 100~K\cite{bruck1996magnetic}, so the reduction of the N\'eel order parameter alone cannot account for it. To examine the origin of the AHE, Fig.~\ref{Fig_5}d shows $|\sigma_{xy}^{\mathrm{A}}|$ as a function of $\sigma_{xx}$ below 100~K, where the ordered moment remains relatively robust. Between 20 and 100~K, the data follow $|\sigma_{xy}^{\mathrm{A}}|\propto\sigma_{xx}^{n}$ with $n\approx2.2$ ($n\approx2.0$ after normalizing by the ordered Mn moment; see SI), whereas below 20~K, $\sigma_{xy}^{\mathrm{A}}$ levels off at $\approx50~\Omega^{-1}\,\mathrm{cm}^{-1}$. With $\sigma_{xx}$ ranging from $\approx4.6\times10^{4}$ at 2~K to $\approx1.8\times10^{4}~\Omega^{-1}\,\mathrm{cm}^{-1}$ at 100~K, MnPtAl lies near the boundary between the moderately dirty regime ($\sigma_{xx}\approx10^{4}$--$10^{6}~\Omega^{-1}\,\mathrm{cm}^{-1}$), where the intrinsic Berry-curvature mechanism is expected to dominate, and the dirty regime ($\sigma_{xx}\lesssim10^{4}~\Omega^{-1}\,\mathrm{cm}^{-1}$), where the intrinsic contribution is progressively suppressed\cite{onoda2006intrinsic,nagaosa_anomalous_2010,miyasato_crossover_2007}. The magnitude of the AHC, which is comparable to the intrinsic value obtained from first-principles calculations (see below),together with its near independence of $\sigma_{xx}$ below 20~K, points to a predominantly intrinsic origin at low temperatures. The $\sigma_{xx}^{2}$ scaling observed above 20~K, however, requires further consideration. Here, $\sigma_{xx}$ is tuned by temperature-dependent scattering within a single sample, rather than by varying the disorder level. Within the Tian--Ye--Jin (TYJ) framework\cite{tian_proper_2009}, the extrinsic contributions associated with static disorder (skew scattering and side jump) scale as $\sigma_{xx}^{2}$, with a prefactor determined by the residual resistivity, whereas the intrinsic contribution is independent of $\sigma_{xx}$. A dominant disorder-driven extrinsic contribution would however be expected to exhibit the same $\sigma_{xx}^{2}$ scaling down to the lowest temperatures, which is difficult to reconcile with the observed low-temperature plateau (see SI). Given the predominantly intrinsic character of the low-temperature AHC, one possible explanation is that, beyond the conventional TYJ description, the intrinsic contribution itself becomes temperature dependent. The crossover between the moderately dirty and dirty regimes is governed not by $\sigma_{xx}$ itself but by the quasiparticle damping $\hbar/\tau$ ($\tau$ being the scattering time) relative to the minimum band splitting near $E_\mathrm{F}$. Once $\hbar/\tau$ becomes comparable to this splitting, the intrinsic AHC may lose its scattering independence and is progressively suppressed\cite{Kontani_2007}.  This leads to $\sigma_{xy}^{\mathrm{A}}\propto\sigma_{xx}^{1.6}$ in the dirty regime\cite{onoda2006intrinsic,onoda2007}, as reported in a range of ferromagnets\cite{miyasato_crossover_2007,fukumura2007scaling}, while the multi-orbital model of Kontani \textit{et al.} predicts a $\sigma_{xx}^{2}$ dependence\cite{Kontani_2007}, closer to the exponent observed here. Given that MnPtAl lies near the boundary of the dirty regime, increasing thermal scattering by phonons and magnons above 20~K could thus progressively suppress its intrinsic AHC.

To corroborate the experimentally inferred magnetic structure and elucidate the microscopic origin of the Hall response, we performed first-principles density functional theory (DFT) calculations (see Methods for computational details). Total-energy comparisons among different collinear magnetic configurations (see SI) identify A-type antiferromagnetic order as the energetically preferred configuration.  The associated non-relativistic SSG symmetries, $[C_2||C_{6z}t_{c/2}]$ and $[C_2||\mathcal{M}_{z}]$, are manifested in the spatial distribution of the magnetization density, as shown in Fig.~\ref{Fig_6}a,\,b. In reciprocal space, these symmetries give rise to three spin-degenerate nodal planes parallel to the \textit{z}-axis and one perpendicular to it  within the Brillouin zone, as illustrated in Fig.~\ref{Fig_6}c,\,d.  Furthermore, these symmetries enforce complete moment compensation, as evidenced by the spin-resolved density of states (DOS) in Fig.~\ref{Fig_6}e, in which the contributions from opposite spin channels are exactly balanced. Accordingly, MnPtAl exhibits zero net magnetization in the non-relativistic limit, while retaining sizable local Mn moments of $\sim3.5\,\mu_B$. The non-relativistic spin-resolved band structure (Fig.~\ref{Fig_6}f) exhibits spin degeneracy along high-symmetry paths lying within the nodal planes, with momentum-dependent spin splitting away from them. Notably, the spin splitting reverses sign across the nodal planes, as evidenced by the opposite spin splitting along the $L-\Gamma$ and $L'-\Gamma$ directions, characteristic of altermagnetism. The non-relativistic spin-resolved Fermi surface (FS) of MnPtAl (Fig.~\ref{Fig_6}g) reveals a characteristic bulk \textit{g}-wave spin-splitting pattern. The FS cross-section at $k_z=0.5\pi/c$ (Fig.~\ref{Fig_6}h) highlights the symmetry relation between the opposite-spin sheets, which are mapped onto each other by a $C_{6z}$ rotation.

Inclusion of SOC energetically favors the Mn moments to align along $[01\bar{1}0]$ (see SI), corresponding to the MSG $Cm'c'm$, consistent with our experimental inference. This MSG permits a finite spontaneous magnetization along the $z$-axis, enabled by SOC. However, the calculated magnetization, expected to be of the order of $10^{-3}~\mu_{\mathrm B}/\mathrm{Mn}$, is comparable to the numerical accuracy of the calculation and therefore cannot be reliably resolved. In contrast, the intrinsic AHC, which arises from the Berry curvature ($\mathbf{\Omega}(\mathbf{k})$) integrated over the occupied electronic states (see SI), can attain a substantial magnitude depending on the underlying electronic structure. Like the Hall vector $\mathbf{h}$, the Berry curvature is a time-reversal-odd axial vector whose momentum-space distribution is constrained by the magnetic symmetries. The ordinary mirror $\mathcal{M}_z$ makes $\Omega_x$ and $\Omega_y$ odd and $\Omega_z$ even under $k_z\rightarrow-k_z$ (see SI). The antiunitary operations $C_{2x}\mathcal{T}$ and $C_{2y}\mathcal{T}$, generated by combining the primed mirrors of $Cm'c'm$ with inversion, give $\Omega_x(-k_x,k_y,k_z)=-\Omega_x(k_x,k_y,k_z)$ and $\Omega_y(k_x,-k_y,k_z)=-\Omega_y(k_x,k_y,k_z)$ (see SI), while leaving $\Omega_z$ even. Consequently, $\Omega_x$ and $\Omega_y$, although finite locally, cancel upon integration over the Brillouin zone (see SI), whereas $\Omega_z$ is even under all symmetry operations and yields a finite net contribution. Figure~\ref{Fig_6}i shows the distribution of $\Omega_z$ in the $k_z=0.5\pi/c$ plane, exhibiting the symmetric distribution with respect to both $k_x$ and $k_y$. Consistent with this symmetry analysis, the calculated AHC as a function of Fermi energy (Fig.~\ref{Fig_6}j) exhibits a finite $\sigma_{xy}$, while $\sigma_{yz}$ and $\sigma_{zx}$ vanish identically, in agreement with the experimental observations (Fig.~\ref{Fig_3_modified}). Reversing the N\'eel vector from $\mathbf{L}^{+}$ to $\mathbf{L}^{-}$ inverts $\sigma_{xy}$ over the entire energy range, highlighting its direct coupling to the altermagnetic N\'eel order. At the Fermi level, the intrinsic AHC reaches $\approx-80~\Omega^{-1}\,\mathrm{cm}^{-1}$, comparable in magnitude to the low-temperature experimental single-domain AHC value of $\approx-50~\Omega^{-1}\,\mathrm{cm}^{-1}$. Notably, $E_\mathrm{F}$ lies within a narrow feature of $\sigma_{xy}(E)$, with $\sigma_{xy}$ changing sign $\approx60$~meV below $E_\mathrm{F}$, so that a quasiparticle broadening of a few tens of meV can substantially reduce the intrinsic AHC, consistent with the smaller experimental value and with the damping scenario discussed above.

\section*{Conclusion}
Our results establish MnPtAl as a metallic Hall-active altermagnet exhibiting a sizable spontaneous AHE. Through the combined evidence from single-crystal neutron diffraction, magnetization, magnetotransport and first-principles calculations, we identify the magnetic configuration associated with the magnetic space group \(Cm'c'm\), which permits a Hall vector and a spontaneous magnetization along the crystallographic \(c\)-axis. Despite the nearly compensated magnetic structure and an extremely small spontaneous moment, MnPtAl exhibits a remanent AHC of $\approx -44~\Omega^{-1}\,\mathrm{cm}^{-1}$ at 2~K, which reaches $\approx-50~\Omega^{-1}\,\mathrm{cm}^{-1}$ in the predominantly single-domain state, substantially exceeding the values reported for the semiconducting altermagnets $\alpha$-MnTe and FeS.

The Hall response is not governed solely by the net magnetization. The Hall signal remains finite when the magnetization passes through zero during field-sweep cycle, revealing a contribution associated with the underlying N\'eel order that is distinct from the conventional magnetization-dependent anomalous Hall response. Our decomposition of the Hall response shows that this N\'eel-order-associated contribution dominates at remanence, whereas the magnetization-dependent contribution grows with applied field and becomes dominant at high fields.  The temperature dependence of the AHC further sheds light on its microscopic origin. Below $\sim20$~K, the AHC is nearly independent of $\sigma_{xx}$, pointing to a predominantly intrinsic, Berry-curvature origin in the moderately dirty regime. Above 20~K, the AHC decreases approximately as $\sigma_{xx}^{2}$, considerably faster than the ordered moment, suggesting a progressive suppression of the intrinsic AHC as thermal scattering increases quasiparticle damping and drives the system towards the dirty regime. First-principles calculations corroborate the altermagnetic electronic structure and the intrinsic origin of the low-temperature AHC, yielding a symmetry-allowed Hall conductivity of magnitude comparable to experiment. Together, these results show that altermagnetic order can generate a sizable, predominantly intrinsic spontaneous Hall response, governed primarily by the N\'eel-order contribution rather than the net magnetization, establishing metallic MnPtAl as a promising platform for exploring Berry-curvature-driven Hall phenomena in compensated magnetic systems.

\section*{Methods}
\textit{Crystal growth and characterization}: Single crystals of MnPtAl were synthesized using the Bridgman--Stockbarger method. A polycrystalline precursor ingot was first prepared by arc melting high-purity constituent elements with a nominal molar ratio of $\mathrm{Mn}:\mathrm{Pt}:\mathrm{Al}=1.05:1.00:1.00$. The excess Mn was used to compensate for its evaporation during the high-temperature synthesis. The resulting ingot was subsequently sealed inside a tantalum crucible under an argon atmosphere using an arc-melting furnace. The sealed crucible was placed in a Bridgman furnace, heated to 1623 K, and held at this temperature for 24 h to ensure complete melting and homogenization. Crystal growth was then achieved by slowly translating the crucible through the furnace temperature gradient over a period of five days. 

The elemental composition was determined by energy-dispersive X-ray spectroscopy (EDS) using a field-emission scanning electron microscope (FESEM, \textit{Quanta 250 FEG}) equipped with a silicon drift detector (SDD). Measurements were performed at an accelerating voltage of 25 kV with an acquisition time of 60 s. The crystal structure was determined by single-crystal X-ray diffraction (SCXRD) using a \textit{Bruker D8 Quest} diffractometer equipped with a Photon II area detector and a Mo $K_\alpha$ radiation source ($\lambda = 0.71073$ \AA). A well-shaped single crystal was selected under an optical microscope, mounted on a MiTeGen loop using Paratone oil, and measured at room temperature. Diffraction data were collected with an exposure time of 4 s per frame and a rotation step of $1^\circ$. Data integration, scaling, and multiscan absorption correction were performed using the APEX5 software suite. The crystal structure was solved using Superflip and refined against $F^2$ by full-matrix least-squares methods using Jana2006\cite{palatinus_superflip_2007,petvrivcek2014crystallographic}. The phase purity was assessed by powder X-ray diffraction (PXRD) using a \textit{Rigaku SmartLab} diffractometer equipped with a 9 kW Cu $K_\alpha$  ($\lambda = 1.5418$ \AA) X-ray source. Rietveld refinement of the PXRD data was performed using Jana2006. The crystallographic orientation was determined by Laue X-ray diffraction prior to cutting the crystal along the desired crystallographic directions for magnetization and magnetotransport measurements. 

\textit{Magnetotransport and magnetization measurements}: Magnetization measurements were performed using the vibrating sample magnetometry (VSM) option of a physical property measurement system (PPMS, Dynacool, Quantum Design, 9~T). Magnetotransport measurements were carried out in the same PPMS using its electrical transport option (ETO). The longitudinal and Hall resistivities were measured using the standard four-probe technique to eliminate the contribution from contact resistance. Electrical contacts were made by attaching thin Pt wires to the sample surface using silver paste. To eliminate spurious contributions arising from contact misalignment, the longitudinal and Hall resistivities were symmetrized and antisymmetrized, respectively, by combining data from opposite field-sweep directions. Specifically, the positive-field down-sweep branch was paired with the negative-field up-sweep branch, while the positive-field up-sweep branch was paired with the negative-field down-sweep branch. The resulting resistivities were calculated as
\begin{align}
    \rho_{ii}(B)&=\frac{\rho_{ii}^{\downarrow}(+B)+\rho_{ii}^{\uparrow}(-B)}{2}\\
    \rho_{ji}(B)&=\frac{\rho_{ji}^{\downarrow}(+B)-\rho_{ji}^{\uparrow}(-B)}{2},
\end{align}
and analogously for the opposite pair of sweep branches. Here, \(\downarrow\) and \(\uparrow\) denote decreasing and increasing field, respectively; $i$ and $j$ denote the current and voltage measurement directions, respectively, with $i\neq j$ for the Hall geometry.

\textit{Single-crystal neutron diffraction}: Single-crystal neutron diffraction measurements were performed on the SXD time-of-flight Laue diffractometer at the ISIS Neutron and Muon Source, Rutherford Appleton Laboratory (RAL), UK\cite{keen2006sxd}. The SXD instrument enables the simultaneous collection of three-dimensional reciprocal-space information over a broad range of neutron wavelengths, allowing extensive reciprocal-space coverage through measurements at multiple crystal orientations. A high-quality single crystal, with approximate dimensions of $2\times2\times2~\mathrm{mm}^3$, was mounted on an aluminium support pin using thin strips of aluminium tape. The sample was subsequently placed under He exchange gas and cooled with a closed-cycle cryogenic system. Neutron diffraction datasets were collected at 5 K and 320 K, corresponding to the magnetically ordered and paramagnetic states, respectively. The collected datasets were integrated and reduced using the SXD2001 software suite\cite{gutmann2005sxd2001}. Reflections satisfying the criterion $I>3\sigma(I)$, where $I$ and $\sigma(I)$ denote the integrated intensity and its estimated standard uncertainty, respectively, were retained for subsequent structural refinements. The crystallographic and magnetic structures were refined using the Jana2020 software package\cite{petvrivcek2023jana2020}. Extinction effects were accounted for using the isotropic type-II Becker--Coppens formalism\cite{becker1974extinction}, with the corresponding extinction parameters refined simultaneously with the structural parameters.

\textit{First-principles calculations}: First-principles calculations were carried out within the density functional theory (DFT) framework using the Quantum ESPRESSO package.\cite{giannozzi2009quantum} The calculations employed a plane-wave basis set together with projector augmented wave (PAW) pseudopotentials\cite{blochl1994projector}. The exchange-correlation effects were treated using the Perdew–Burke–Ernzerhof (PBE) functional within the generalized gradient approximation (GGA)~\cite{perdew1996generalized}. A kinetic energy cutoff of 60 Ry was used for the plane-wave expansion. The crystal structure was optimized using a \(10\times 10 \times 8\) Monkhorst–Pack \(k\)-point grid, whereas a finer \(16 \times 16 \times 12\) grid was employed for the electronic structure calculations. The self-consistent calculations were considered converged when the total energy difference between successive iterations was below \(10^{-9}\) Ry.

For the AHC, SOC was included in the calculations. The resulting electronic structure was further represented in terms of maximally localized Wannier functions using the Wannier90 package~\cite{mostofi2014updated}. The Wannier Hamiltonian was then used to interpolate the electronic structure over a dense \(k\)-point mesh, and the AHC was evaluated using the WannierBerri package~\cite{tsirkin2021high}.

\bibliographystyle{unsrt}
\bibliography{References}

@article{kubler2014non,
  title={Non-collinear antiferromagnets and the anomalous {Hall} effect},
  author={K{\"u}bler, J{\"u}rgen and Felser, Claudia},
  journal={Europhys. Lett.},
  volume={108},
  number={6},
  pages={67001},
  year={2014},
  publisher={EDP Sciences, IOP Publishing and Societ{\`a} Italiana di Fisica}
}

@article{nomoto2024high,
  title={High-throughput calculations of antiferromagnets hosting anomalous transport phenomena},
  author={Nomoto, Takuya and Minami, Susumu and Yanagi, Yuki and Suzuki, Michi-To and Koretsune, Takashi and Arita, Ryotaro},
  journal={Phys. Rev. B},
  volume={109},
  number={9},
  pages={094435},
  year={2024},
  publisher={APS}
}

@article{takagi2025spontaneous,
  title={Spontaneous {Hall} effect induced by collinear antiferromagnetic order at room temperature},
  author={Takagi, Rina and Hirakida, Ryosuke and Settai, Yuki and Oiwa, Rikuto and Takagi, Hirotaka and Kitaori, Aki and Yamauchi, Kensei and Inoue, Hiroki and Yamaura, Jun-ichi and Nishio-Hamane, Daisuke and others},
  journal={Nat. Mater.},
  volume={24},
  number={1},
  pages={63--68},
  year={2025},
  publisher={Nature Publishing Group UK London}
}

@article{Buschow1984,
  title = {Crystal structure and magnetic properties of {PtMnGa} and {PtMnAl}},
  volume = {99},
  ISSN = {0022-5088},
  url = {http://dx.doi.org/10.1016/0022-5088(84)90341-2},
  DOI = {10.1016/0022-5088(84)90341-2},
  number = {1},
  journal = {J. Less-Common Met.},
  publisher = {Elsevier BV},
  author = {Buschow,  K.H.J. and De Mooij,  D.B.},
  year = {1984},
  month = May,
  pages = {125–130}
}

@article{SUN2026418990,
title = {Large anomalous {Hall} effect in the {$g$}-wave altermagnet {MnPtAl}},
journal = {Physica B.},
volume = {739},
pages = {418990},
year = {2026},
issn = {0921-4526},
doi = {https://doi.org/10.1016/j.physb.2026.418990},
url = {https://www.sciencedirect.com/science/article/pii/S0921452626007532},
author = {Ruizu Sun and Pengju Wu and Shiling Yu and Tao Zhu}
}

@article{Hiraishi2024,
  title = {{Nonmagnetic Ground State in RuO$_2$
 Revealed by Muon Spin Rotation}},
  volume = {132},
  ISSN = {1079-7114},
  url = {http://dx.doi.org/10.1103/PhysRevLett.132.166702},
  DOI = {10.1103/physrevlett.132.166702},
  number = {16},
  journal = {Phys. Rev. Lett.},
  publisher = {American Physical Society (APS)},
  author = {Hiraishi,  M. and Okabe,  H. and Koda,  A. and Kadono,  R. and Muroi,  T. and Hirai,  D. and Hiroi,  Z.},
  year = {2024},
  month = Apr 
}

@article{Keler2024,
  title = {Absence of magnetic order in{ RuO$_2$}: insights from $\mu${SR} spectroscopy and neutron diffraction},
  volume = {2},
  ISSN = {2948-2119},
  url = {http://dx.doi.org/10.1038/s44306-024-00055-y},
  DOI = {10.1038/s44306-024-00055-y},
  number = {1},
  journal = {npj Spintronics},
  publisher = {Springer Science and Business Media LLC},
  author = {Ke{\ss}ler,  Philipp and Garcia-Gassull,  Laura and Suter,  Andreas and Prokscha,  Thomas and Salman,  Zaher and Khalyavin,  Dmitry and Manuel,  Pascal and Orlandi,  Fabio and Mazin,  Igor I. and Valentí,  Roser and Moser,  Simon},
  year = {2024},
  month = Oct 
}

@article{liu2026symmetry,
  title={Symmetry classification of magnetic orders using oriented spin space groups},
  author={Liu, Yuntian and Chen, Xiaobing and Yu, Yutong and Etxebarria, Jes{\'u}s and Perez-Mato, J Manuel and Liu, Qihang},
  journal={Nature},
  volume={652},
  number={8111},
  pages={869--873},
  year={2026},
  publisher={Nature Publishing Group UK London}
}

@article{kiyohara2016giant,
  title={Giant anomalous {Hall} effect in the chiral antiferromagnet {Mn$_3$Ge}},
  author={Kiyohara, Naoki and Tomita, Takahiro and Nakatsuji, Satoru},
  journal={Phys. Rev. Appl.},
  volume={5},
  number={6},
  pages={064009},
  year={2016},
  publisher={APS}
}

@article{nayak2016large,
  title={Large anomalous {Hall} effect driven by a nonvanishing {Berry} curvature in the noncolinear antiferromagnet {Mn$_3$Ge}},
  author={Nayak, Ajaya K and Fischer, Julia Erika and Sun, Yan and Yan, Binghai and Karel, Julie and Komarek, Alexander C and Shekhar, Chandra and Kumar, Nitesh and Schnelle, Walter and K{\"u}bler, J{\"u}rgen and others},
  journal={Sci. Adv.},
  volume={2},
  number={4},
  pages={e1501870},
  year={2016},
  publisher={American Association for the Advancement of Science}
}

@article{chen2014anomalous,
  title={Anomalous {Hall} effect arising from noncollinear antiferromagnetism},
  author={Chen, Hua and Niu, Qian and MacDonald, Allan H},
  journal={Phys. Rev. Lett.},
  volume={112},
  number={1},
  pages={017205},
  year={2014},
  publisher={APS}
}

@article{blochl1994projector,
  title={Projector augmented-wave method},
  author={Bl{\"o}chl, Peter E},
  journal={Phys. Rev. B},
  volume={50},
  number={24},
  pages={17953},
  year={1994},
  publisher={APS}
}

@article{cheong2024altermagnetism,
  title={Altermagnetism with non-collinear spins},
  author={Cheong, Sang-Wook and Huang, Fei-Ting},
  journal={npj Quantum Mater.},
  volume={9},
  number={1},
  pages={13},
  year={2024},
  publisher={Nature Publishing Group UK London}
}

@article{nagaosa_anomalous_2010,
	title = {Anomalous {{Hall}} effect},
	volume = {82},
	url = {https://link.aps.org/doi/10.1103/RevModPhys.82.1539},
	doi = {10.1103/RevModPhys.82.1539},
	number = {2},
	urldate = {2026-04-29},
	journal = {Rev. Mod. Phys.},
	publisher = {American Physical Society},
	author = {Nagaosa, Naoto and Sinova, Jairo and Onoda, Shigeki and MacDonald, A. H. and Ong, N. P.},
	month = may,
	year = {2010},
	pages = {1539--1592},
}

@article{nakatsuji2015large,
  title={Large anomalous {Hall} effect in a non-collinear antiferromagnet at room temperature},
  author={Nakatsuji, Satoru and Kiyohara, Naoki and Higo, Tomoya},
  journal={Nature},
  volume={527},
  number={7577},
  pages={212--215},
  year={2015},
  publisher={Nature Publishing Group UK London}
}

@article{tian_proper_2009,
	title = {Proper {Scaling} of the {Anomalous} {{Hall}} {Effect}},
	volume = {103},
	url = {https://link.aps.org/doi/10.1103/PhysRevLett.103.087206},
	doi = {10.1103/PhysRevLett.103.087206},
	number = {8},
	urldate = {2026-04-29},
	journal = {Phys. Rev. Lett.},
	publisher = {American Physical Society},
	author = {Tian, Yuan and Ye, Li and Jin, Xiaofeng},
	month = aug,
	year = {2009},
	pages = {087206},
}

@article{miyasato_crossover_2007,
	title = {Crossover {Behavior} of the {Anomalous} {{Hall}} {Effect} and {Anomalous} {Nernst} {Effect} in {Itinerant} {Ferromagnets}},
	volume = {99},
	url = {https://link.aps.org/doi/10.1103/PhysRevLett.99.086602},
	doi = {10.1103/PhysRevLett.99.086602},
	number = {8},
	urldate = {2026-04-29},
	journal = {Phys. Rev. Lett.},
	publisher = {American Physical Society},
	author = {Miyasato, T. and Abe, N. and Fujii, T. and Asamitsu, A. and Onoda, S. and Onose, Y. and Nagaosa, N. and Tokura, Y.},
	month = aug,
	year = {2007},
	pages = {086602},
}

@article{xiao_berry_2010,
	title = {Berry phase effects on electronic properties},
	volume = {82},
	url = {https://link.aps.org/doi/10.1103/RevModPhys.82.1959},
	doi = {10.1103/RevModPhys.82.1959},
	number = {3},
	urldate = {2026-04-29},
	journal = {Rev. Mod. Phys.},
	publisher = {American Physical Society},
	author = {Xiao, Di and Chang, Ming-Che and Niu, Qian},
	month = jul,
	year = {2010},
	pages = {1959--2007},
}

@article{smejkal2022,
  title={Emerging research landscape of altermagnetism},
  author={Šmejkal, Libor and Sinova, Jairo and Jungwirth, Tomas},
  journal={Phys. Rev. X},
  volume={12},
  number={4},
  pages={040501},
  year={2022},
  doi={10.1103/PhysRevX.12.040501}
}

@article{gonzalez2023,
   author = {R. D. Gonzalez Betancourt and J. Zubáč and R. Gonzalez-Hernandez and K. Geishendorf and Z. Šobáň and G. Springholz and K. Olejník and L. Šmejkal and J. Sinova and T. Jungwirth and S. T.B. Goennenwein and A. Thomas and H. Reichlová and J. Železný and D. Kriegner},
   doi = {10.1103/PhysRevLett.130.036702},
   issn = {10797114},
   issue = {3},
   journal = {Phys. Rev. Lett.},
   month = {1},
   pmid = {36763381},
   publisher = {American Physical Society},
   title = {Spontaneous Anomalous {{Hall}} Effect Arising from an Unconventional Compensated Magnetic Phase in a Semiconductor},
   volume = {130},
   year = {2023},
}

@article{Feng2022,
   author = {Zexin Feng and Xiaorong Zhou and Libor Šmejkal and Lei Wu and Zengwei Zhu and Huixin Guo and Rafael González-Hernández and Xiaoning Wang and Han Yan and Peixin Qin and Xin Zhang and Haojiang Wu and Hongyu Chen and Ziang Meng and Li Liu and Zhengcai Xia and Jairo Sinova and Tomáš Jungwirth and Zhiqi Liu},
   doi = {10.1038/s41928-022-00866-z},
   issn = {25201131},
   issue = {11},
   journal = {Nat. Electron.},
   pages = {735-743},
   publisher = {Nature Research},
   title = {An anomalous {{Hall}} effect in altermagnetic ruthenium dioxide},
   volume = {5},
   year = {2022},
}

@article{mejkal2022,
  title = {Beyond Conventional Ferromagnetism and Antiferromagnetism: A Phase with Nonrelativistic Spin and Crystal Rotation Symmetry},
  volume = {12},
  ISSN = {2160-3308},
  url = {http://dx.doi.org/10.1103/PhysRevX.12.031042},
  DOI = {10.1103/physrevx.12.031042},
  number = {3},
  journal = {Phys. Rev. X},
  publisher = {American Physical Society (APS)},
  author = {Šmejkal,  Libor and Sinova,  Jairo and Jungwirth,  Tomas},
  year = {2022},
}

@article{perdew1996generalized,
  title = {Generalized Gradient Approximation Made Simple},
  author = {Perdew, John P. and Burke, Kieron and Ernzerhof, Matthias},
  journal = {Phys. Rev. Lett.},
  volume = {77},
  issue = {18},
  pages = {3865--3868},
  numpages = {0},
  year = {1996},
  publisher = {American Physical Society},
  doi = {10.1103/PhysRevLett.77.3865},
  url = {https://link.aps.org/doi/10.1103/PhysRevLett.77.3865}
}

@article{palatinus_superflip_2007,
	title = {{SUPERFLIP} – a computer program for the solution of crystal structures by charge flipping in arbitrary dimensions},
	volume = {40},
	issn = {0021-8898},
	url = {https://journals.iucr.org/j/issues/2007/04/00/db5026/},
	doi = {10.1107/S0021889807029238},
	language = {en},
	number = {4},
	urldate = {2026-05-05},
	journal = {J. Appl. Cryst.},
	publisher = {International Union of Crystallography},
	author = {Palatinus, L. and Chapuis, G.},
	month = aug,
	year = {2007},
	pages = {786--790},
}

@article{petvrivcek2014crystallographic,
  title={Crystallographic computing system {JANA2006}: general features},
  author={Pet{\v{r}}{\'\i}{\v{c}}ek, V{\'a}clav and Du{\v{s}}ek, Michal and Palatinus, Luk{\'a}{\v{s}}},
  journal={Z. Kristallogr. Cryst. Mater.},
  volume={229},
  number={5},
  pages={345--352},
  year={2014},
  publisher={De Gruyter Oldenbourg}
}

@article{tsirkin2021high,
  title={High performance Wannier interpolation of Berry curvature and related quantities with WannierBerri code},
  author={Tsirkin, Stepan S},
  journal={npj Computational Materials},
  volume={7},
  number={1},
  pages={33},
  year={2021},
  publisher={Nature Publishing Group UK London}
}

@article{mostofi2014updated,
  title={An updated version of wannier90: A tool for obtaining maximally-localised Wannier functions},
  author={Mostofi, Arash A and Yates, Jonathan R and Pizzi, Giovanni and Lee, Young-Su and Souza, Ivo and Vanderbilt, David and Marzari, Nicola},
  journal={Computer Physics Communications},
  volume={185},
  number={8},
  pages={2309--2310},
  year={2014},
  publisher={Elsevier}
}

@article{giannozzi2009quantum,
  title={QUANTUM ESPRESSO: a modular and open-source software project for quantum simulations of materials},
  author={Giannozzi, Paolo and Baroni, Stefano and Bonini, Nicola and Calandra, Matteo and Car, Roberto and Cavazzoni, Carlo and Ceresoli, Davide and Chiarotti, Guido L and Cococcioni, Matteo and Dabo, Ismaila and others},
  journal={Journal of physics: Condensed matter},
  volume={21},
  number={39},
  pages={395502},
  year={2009},
  publisher={IOP Publishing}
}

@article{bruck1996magnetic,
  title={Magnetic properties and structure of MnPtAl},
  author={Bruck, E and Arons, RR and Buschow, KHJ and Boer, FR de},
  journal={Journal of magnetism and magnetic materials},
  volume={157},
  number={158},
  pages={395--396},
  year={1996},
  publisher={Amsterdam: North-Holland Pub. Co., 1975-}
}

@article{keen2006sxd,
  title={SXD--the single-crystal diffractometer at the ISIS spallation neutron source},
  author={Keen, David A and Gutmann, Matthias J and Wilson, Chick C},
  journal={Applied Crystallography},
  volume={39},
  number={5},
  pages={714--722},
  year={2006},
  publisher={International Union of Crystallography}
}

@article{gutmann2005sxd2001,
  title={SXD2001-a program for treating data from TOF neutron single-crystal diffraction},
  author={Gutmann, Matthias},
  journal={Acta Cryst. A},
  volume={61},
  pages={c164},
  year={2005}
}

@article{petvrivcek2023jana2020,
  title={Jana2020--a new version of the crystallographic computing system Jana},
  author={Pet{\v{r}}{\'\i}{\v{c}}ek, V{\'a}clav and Palatinus, Luk{\'a}{\v{s}} and Pl{\'a}{\v{s}}il, Jakub and Du{\v{s}}ek, Michal},
  journal={Zeitschrift f{\"u}r Kristallographie-Crystalline Materials},
  volume={238},
  number={7-8},
  pages={271--282},
  year={2023},
  publisher={De Gruyter}
}

@article{becker1974extinction,
  title={Extinction within the limit of validity of the Darwin transfer equations. II. Refinement of extinction in spherical crystals of SrF2 and LiF},
  author={Becker, Pierre J and Coppens, Philip},
  journal={Foundations of Crystallography},
  volume={30},
  number={2},
  pages={148--153},
  year={1974},
  publisher={International Union of Crystallography}
}

@article{onoda2006intrinsic,
  title={Intrinsic versus extrinsic anomalous Hall effect in ferromagnets},
  author={Onoda, Shigeki and Sugimoto, Naoyuki and Nagaosa, Naoto},
  journal={Physical review letters},
  volume={97},
  number={12},
  pages={126602},
  year={2006},
  publisher={APS}
}

@article{Kontani_2007,
  title = {Intrinsic anomalous Hall effect in ferromagnetic metals studied by the multi-$d$-orbital tight-binding model},
  author = {Kontani, Hiroshi and Tanaka, Takuro and Yamada, Kosaku},
  journal = {Phys. Rev. B},
  volume = {75},
  issue = {18},
  pages = {184416},
  numpages = {11},
  year = {2007},
  month = {May},
  publisher = {American Physical Society},
  doi = {10.1103/PhysRevB.75.184416},
  url = {https://link.aps.org/doi/10.1103/PhysRevB.75.184416}
}

@article{onoda2007,
  title = {Quantum transport theory of anomalous electric, thermoelectric, and thermal Hall effects in ferromagnets},
  author = {Onoda, Shigeki and Sugimoto, Naoyuki and Nagaosa, Naoto},
  journal = {Phys. Rev. B},
  volume = {77},
  issue = {16},
  pages = {165103},
  numpages = {20},
  year = {2008},
  month = {Apr},
  publisher = {American Physical Society},
  doi = {10.1103/PhysRevB.77.165103},
  url = {https://link.aps.org/doi/10.1103/PhysRevB.77.165103}
}

@article{reichlova2024observation,
  title={Observation of a spontaneous anomalous Hall response in the Mn5Si3 d-wave altermagnet candidate},
  author={Reichlova, Helena and Lopes Seeger, Rafael and Gonz{\'a}lez-Hern{\'a}ndez, Rafael and Kounta, Ismaila and Schlitz, Richard and Kriegner, Dominik and Ritzinger, Philipp and Lammel, Michaela and Leivisk{\"a}, Miina and Birk Hellenes, Anna and others},
  journal={Nature Communications},
  volume={15},
  number={1},
  pages={4961},
  year={2024},
  publisher={Nature Publishing Group UK, London}
}

@article{menshikov1990magnetic,
  title={Magnetic structure and phase transformations in Mn5Si3},
  author={Menshikov, AZ and Vokhmyanin, AP and Dorofeev, Yu A},
  journal={physica status solidi (b)},
  volume={158},
  number={1},
  pages={319--328},
  year={1990},
  publisher={Wiley Online Library}
}

@article{gottschilch2012study,
  title={Study of the antiferromagnetism of Mn5Si3: an inverse magnetocaloric effect material},
  author={Gottschilch, Michael and Gourdon, Olivier and Persson, Joerg and De La Cruz, Clarina and Petricek, Vaclav and Brueckel, Thomas},
  journal={Journal of materials chemistry},
  volume={22},
  number={30},
  pages={15275--15284},
  year={2012},
  publisher={The Royal Society of Chemistry}
}

@article{biniskos2022complex,
  title={Complex magnetic structure and spin waves of the noncollinear antiferromagnet Mn 5 Si 3},
  author={Biniskos, Nikolaos and Dos Santos, FJ and Schmalzl, K and Raymond, St{\'e}phane and dos Santos Dias, M and Persson, J and Marzari, N and Bl{\"u}gel, S and Lounis, S and Br{\"u}ckel, T},
  journal={Physical Review B},
  volume={105},
  number={10},
  pages={104404},
  year={2022},
  publisher={APS}
}

@article{fukumura2007scaling,
  title={A scaling relation of anomalous Hall effect in ferromagnetic semiconductors and metals},
  author={Fukumura, Tomoteru and Toyosaki, Hidemi and Ueno, Kazunori and Nakano, Masaki and Yamasaki, Takashi and Kawasaki, Masashi},
  journal={Japanese Journal of Applied Physics},
  volume={46},
  number={7L},
  pages={L642},
  year={2007}
}

@article{jungwirth2026altermagnetic,
  title={Altermagnetic spintronics},
  author={Jungwirth, Tomas and Sinova, J and Wadley, P and Kriegner, D and Reichlova, H and Krizek, F and Ohno, H and {\v{S}}mejkal, L},
  journal={Nature Physics},
  pages={1--10},
  year={2026},
  publisher={Nature Publishing Group UK, London}
}

@article{reimers2024direct,
  title={Direct observation of altermagnetic band splitting in CrSb thin films},
  author={Reimers, Sonka and Odenbreit, Lukas and {\v{S}}mejkal, Libor and Strocov, Vladimir N and Constantinou, Procopios and Hellenes, Anna B and Jaeschke Ubiergo, Rodrigo and Campos, Warlley H and Bharadwaj, Venkata K and Chakraborty, Atasi and others},
  journal={Nature Communications},
  volume={15},
  number={1},
  pages={2116},
  year={2024},
  publisher={Nature Publishing Group UK, London}
}

@article{krempasky2024altermagnetic,
  title={Altermagnetic lifting of Kramers spin degeneracy},
  author={Krempask{\`y}, Juraj and {\v{S}}mejkal, L and D’souza, SW and Hajlaoui, M and Springholz, G and Uhl{\'\i}{\v{r}}ov{\'a}, K and Alarab, F and Constantinou, PC and Strocov, V and Usanov, D and others},
  journal={Nature},
  volume={626},
  number={7999},
  pages={517--522},
  year={2024},
  publisher={Nature Publishing Group UK, London}
}

@article{song2025altermagnets,
  title={Altermagnets as a new class of functional materials},
  author={Song, Cheng and Bai, Hua and Zhou, Zhiyuan and Han, Lei and Reichlova, Helena and Dil, J Hugo and Liu, Junwei and Chen, Xianzhe and Pan, Feng},
  journal={Nature Reviews Materials},
  volume={10},
  number={6},
  pages={473--485},
  year={2025},
  publisher={Nature Publishing Group UK, London}
}

@article{bai2024altermagnetism,
  title={Altermagnetism: Exploring new frontiers in magnetism and spintronics},
  author={Bai, Ling and Feng, Wanxiang and Liu, Siyuan and {\v{S}}mejkal, Libor and Mokrousov, Yuriy and Yao, Yugui},
  journal={Advanced Functional Materials},
  volume={34},
  number={49},
  pages={2409327},
  year={2024},
  publisher={Wiley Online Library}
}

@article{devaraj2026altermagnetism,
  title={Altermagnetism from the viewpoint of chemistry},
  author={Devaraj, Nayana and Bose, Anumita and Reja, Md Afsar and Bandyopadhyay, Arka and Narayan, Awadhesh},
  journal={Chemical Society Reviews},
  volume={55},
  number={20},
  pages={10555--10595},
  year={2026},
  publisher={The Royal Society of Chemistry}
}

\section*{Acknowledgements}

BR acknowledges financial support from the Department of Science and Technology (DST), Government of India, through the Senior Research Fellowship (SRF). NK acknowledges funding under Advanced Research Grant (ARG) Programme from ANRF (File Number: ANRF/ARG/2025/004788/PS and the Max Planck Society for funding under the Max Planck-India partner group project. AN acknowledges support from ANRF core research grant (CRG/2023/000114). JS\ acknowledges ANRF for the Ramanujan Fellowship (Grant No.\ RJF/2019/000046 (SQUID-1986-JS3632)) and POWER Grant No.\ SPG/2021/003136. PPJ would like to thank IIT Kharagpur for the support under the FRAME program (IoE-PJC-FRAME) of IIT Kharagpur. SKK acknowledges CSIR for research fellowship. This research project made use of the instrumentation facility provided by the Technical Research Centre (TRC) at the S. N. Bose National Centre for Basic Sciences, under the Department of Science and Technology, Government of India.

\section*{Author Contributions}
B.R. and N.K. conceived the project, and N.K. supervised it. N.K., C.S. and C.F. grew single crystals. S.K.K. performed the single-crystal X-ray diffraction measurements and structure refinement, with input from P.P.J. B.R. and N.K. performed the magnetization and magnetotransport measurements, and B.R. analyzed the data. K.B. and M.M. assisted with the transport measurements. M.G. performed the neutron diffraction experiments, and S.K. analyzed the neutron diffraction data, with input from M.G. and J.S. N.D. performed the DFT and Berry-curvature calculations, with input from A.N. B.R. wrote the manuscript with input from all authors. All authors discussed the results and commented on the manuscript.

\end{document}